\documentclass[sigconf,nonacm]{acmart}

\usepackage{amsmath,amsfonts}
\usepackage{graphicx}
\usepackage{xspace}
\usepackage{booktabs}

\newcommand{\myframework}{PRIDE\xspace}

\begin{document}

\title{PRIDE: Policy-Driven Replication in a Decentralized Environment}

\author{Xi Wang}
\affiliation{%
  \institution{Tennessee Technological University}
  \city{Cookeville}
  \state{Tennessee}
  \country{USA}
}
\email{xwang45@tntech.edu}

\author{Susmit Shannigrahi}
\affiliation{%
  \institution{Tennessee Technological University}
  \city{Cookeville}
  \state{Tennessee}
  \country{USA}
}
\email{sshannigrahi@tntech.edu}

\begin{abstract}
Collaborations across scientific research, data centers, and enterprise
systems are increasingly adopting federated models where data is published
and retrieved from geographically distributed replicas. Data replication in
these systems is challenging as storage sites are maintained by different
organizations with diverse policies. While traditional replication
strategies focus on system parameters like distance, cost, and capacity,
federated systems require consideration of site-specific policies.
We introduce \myframework{} (Policy-Driven Replication in a Decentralized
Environment), enabling decentralized federations to make policy-driven
replication decisions through a relative entropy-based compatibility
metric, decentralized policy sharing, and adaptive node selection.
\myframework{} combines these with the TOPSIS method for multi-criteria
decision making with $O(D \log N)$ convergence.
Experiments on the NSF FABRIC testbed across ten geographically distributed
WAN nodes show that, for 10\,GB files, \myframework{} reduces replication
time by 43\% relative to closest-node selection and 32\% relative to random
selection, and produces a more balanced load distribution than both
baselines (load imbalance 1.67 vs.\ 2.00), while respecting diverse node
policies.
\end{abstract}


\maketitle

\section{Introduction}

Collaborations across diverse domains, such as scientific research, data
center operations, and enterprise systems, are progressively embracing
federated models~\cite{presley2024hydra, wang2023gnsga, konevcny2015federated}.
Data in these federations is replicated
across nodes maintained by different organizations with different
capacities, capabilities, and local policies.
Traditional replication strategies primarily consider parameters such as
available bandwidth, storage costs, and overall capacity. However, they
often overlook the local policies of individual nodes.

A climate data repository at University~X may prioritize
bandwidth conservation while a genomics research center at NCBI requires
high-speed access; when they participate in a single federation, their
policies conflict at replication time.
A file is placed on a node whose local
policy forbids hosting it, or fails to reach enough policy-compatible
nodes to meet its replication factor, leaving the data under-replicated and
the federation out of compliance with its own constraints.

\begin{figure}[t]
    \centering
    \includegraphics[width=0.85\linewidth]{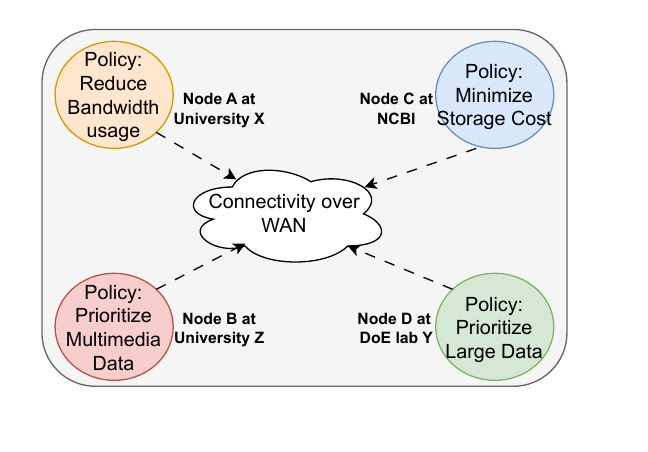}
    \caption{A federation of nodes with different policies}
    \label{fig:overview}
\end{figure}

Figure~\ref{fig:overview} illustrates the setting: a federation
in which each node enforces its own local policy and any node may serve
as a publisher whose data must be replicated to $N$ others.
This diversity in node policies presents a fundamental distributed
systems challenge: how can we design an algorithm that incorporates
arbitrary local policies into a decentralized replication
decision-making process while providing theoretical guarantees?
The decentralized setting rules out the obvious solutions. Flooding
policy state across the federation does not scale as membership and
policies churn; electing a coordinator reintroduces the central authority
the federation is structured to avoid; and hash- or distance-based
placement ignores policy semantics entirely. Each node must therefore
decide using only local knowledge obtained through neighbor exchanges
under bounded message delays, while the resulting selections must still
respect every participant's local policy.

To address this challenge, we present \myframework{} (Policy-Driven
Replication in a Decentralized Environment), which makes three key
algorithmic contributions. First, we show that policy compatibility
between nodes can be quantified locally as a relative-entropy~\cite{kullback1951information}
score over each node's metric distribution,
removing the need for any shared scoring authority. Second, we show that
policies can be disseminated through a gossip-based protocol that
preserves node autonomy, achieves eventual consistency under bounded
message delays, and exposes enough state for each node to rank
replication candidates locally. Third, we show that local ranking via
TOPSIS~\cite{hwang1981methods} (Technique for Order of Preference by Similarity to Ideal Solution) with entropy-derived dynamic weights and an
adaptive selection threshold converges in $O(D \log N)$ rounds to a
stable, policy-respecting configuration.

We evaluate \myframework{} through experimental validation on the FABRIC
testbed~\cite{fabric} across ten geographically distributed WAN nodes.
For 10\,GB transfers, \myframework{} reduces replication time by 43\%
relative to closest-node selection and 32\% relative to random selection,
and produces a more balanced load distribution than both baselines (load
imbalance 1.67 vs.\ 2.00).

\section{Background and Related Work}

\textbf{TOPSIS:} TOPSIS
\cite{hwang1981methods} ranks alternatives by computing, for each
candidate, its Euclidean distance to a hypothetical \emph{ideal} solution
(best value on every criterion) and to a \emph{negative-ideal} solution
(worst value on every criterion); the relative closeness to the ideal
yields a single scalar ranking score.
In our context, TOPSIS allows each node to independently evaluate
replication candidates by considering factors such as replication cost,
time, load balancing, popularity, network latency, storage capacity, and
bandwidth availability without requiring global optimization.

\textbf{Relative Entropy:} While the traditional Entropy method
calculates entropy values independently for each indicator, our
approach uses the Kullback-Leibler divergence~\cite{kullback1951information}.
Nodes measure how the distribution of each performance metric differs
from a uniform reference, the maximum-entropy distribution over the
metric space, enabling identification of
suitable replication partners without centralized coordination.

\textbf{Policy-Based Replication.} Several works have explored policy-driven
replication, particularly in database systems
\cite{brodsky2005policy, chang2008dynamic, belaramani2009pads,
soundararajan2006database}. However, these typically focus on
system-level policies (e.g., degree of replication, number of replicas)
rather than arbitrary local policies. Brodsky's Policy Driven Replication
(PDR) system \cite{brodsky2005policy} prioritizes data protection based
on failure probabilities, but doesn't address general policy
heterogeneity. Chang et al.'s LALW mechanism \cite{chang2008dynamic}
considers historical access patterns but is limited to popularity-based
decisions.
DataFall \cite{moghaddam2018datafall} is the closest
prior work: it implements policy-driven decentralized placement through
hierarchical hash-based checks in which objects ``fall'' through depth
layers until finding a qualified host. \myframework{} differs in
mechanism -- relative-entropy-weighted multi-criteria ranking rather than
hierarchical hashing -- and provides an explicit $O(D \log N)$ convergence bound that DataFall does not.

\textbf{Decentralized Replication approaches:} Recent work has explored decentralized
replication strategies
\cite{aral2018decentralized,
keleher1999decentralized, wang2023gnsga}. While these approaches
avoid central controllers, they typically don't address policy
heterogeneity. Some solutions, like Belaramani et al.'s policy
architecture \cite{belaramani2009pads}, provide frameworks for policy
implementation but still require system-wide policy coordination.
GNSGA~\cite{wang2023gnsga} is the closest prior system in deployment context:
a decentralized replication algorithm evaluated on the NSF FABRIC
testbed for scientific data federations. However, GNSGA treats
participating nodes as policy-neutral, selecting replicas on
performance metrics alone. It provides no mechanism for nodes to
express or enforce local constraints such as bandwidth minimization
or load balancing preferences. \myframework's contribution is orthogonal:
the relative-entropy compatibility metric and gossip-based policy
dissemination add a policy-awareness layer that GNSGA's architecture
does not support.
Our earlier PSMOA~\cite{wang2025psmoa} also uses entropy-weighted TOPSIS,
but as one step inside an NSGA-III evolutionary search that treats
policies as preference weights and constraints, and it was evaluated in
simulation only. \myframework{} instead uses a direct TOPSIS ranking, adds
policy dissemination between nodes, and is evaluated on a wide-area
testbed.

In contrast to all of the above, \myframework{} supports arbitrary local
policies without central coordination, ranks candidates through
entropy-weighted multi-criteria scoring computed from local state, and
provides an explicit $O(D \log N)$ convergence bound for the
decentralized protocol.

\section{System Model and Algorithm} \label{sec:model-algo}

\subsection{System Model} \label{sec:model}

The \myframework{} protocol operates in a distributed system comprising
$N$ nodes $V = \{n_1, n_2, \ldots, n_N\}$, connected by a communication
network represented by graph $G = (V, E)$. Each edge $e \in E$ represents
a bidirectional communication channel between two nodes. The system
operates under a partially synchronous model: communication is
asynchronous but with bounded message delays. For any message $m$ sent
on edge $e$, $\text{delay}(m, e) \leq \Delta$ for some known $\Delta$.
This model captures real-world network behaviors where communication
delays may vary but typically remain within predictable bounds. Nodes
may fail by crashing but do not exhibit Byzantine behavior, with at most
$f < N/2$ simultaneous node failures.

In this decentralized environment, nodes maintain local state
$L_i = (D_i, P_i, S_i)$ where $D_i$ represents local data objects, $P_i$
defines node-specific policies, and $S_i$ tracks system state visible to
$n_i$. Each node maintains only local knowledge and communicates
exclusively with its immediate neighbors. No node possesses complete
global knowledge of the system state or topology; nodes discover and
propagate information through iterative local interactions.

The protocol enables autonomous decision-making through structured
message passing between neighboring nodes. The message space
$M = \{\textsc{Replicate}(r), \textsc{Accept}(a)\}$ facilitates
coordination without requiring central control. The protocol proceeds
through two decentralized phases.
\textbf{Phase~1.} Each node independently calculates Favor scores for
potential replication targets using locally available information about
node states and policies. These suitability scores combine performance
metrics and policy compatibility, determining the most suitable nodes
for replication, as detailed in Section~\ref{sec:algo}.
\textbf{Phase~2.} A node initiates replication by sending
\textsc{Replicate}$(r)$ messages to selected nodes based on its Favor
calculations. Recipients evaluate the request against their local
policies and respond with \textsc{Accept}$(a)$ to participate in the
transfer. Accepted replications execute as direct peer-to-peer transfers
between the participating nodes.

\subsection{Algorithm} \label{sec:algo}

\myframework{} combines relative entropy-based metric weighting with
TOPSIS-based decision making to enable nodes to independently evaluate
replication candidates while considering both performance metrics and
policy compatibility. The algorithm has three components that operate
in a distributed way: a relative entropy mechanism that quantifies
policy and performance differences without global knowledge, a
TOPSIS-based decision process for local evaluation of replication
candidates, and a gossip-based policy dissemination protocol that
facilitates decentralized policy coordination.

\textbf{Data Collection and Normalization} \label{sec:normalization}
Each node $i$ maintains a local view of the system through periodic
collection of metrics from its neighbors. The metrics matrix $X_i$ at
each node represents its knowledge of the system:

\begin{equation}
X =
\begin{bmatrix}
x_{11} & x_{12} & \cdots & x_{1m} \\
x_{21} & x_{22} & \cdots & x_{2m} \\
\vdots & \vdots & \ddots & \vdots \\
x_{n1} & x_{n2} & \cdots & x_{nm}
\end{bmatrix}
\label{eq:matrix}
\end{equation}

where $x_{ij}$ represents node $i$'s value for metric $j$. The metrics
include replication cost, time, load balancing, popularity, latency,
storage capacity, and bandwidth. Each node normalizes its local view
using
\begin{equation}
z_{ij} = \frac{x_{ij}}{\sqrt{\sum_{k=1}^n x_{kj}^2}}.
\label{eq:normal}
\end{equation}
If the resulting normalized values contain negatives, the node applies
alternative normalization:
\begin{equation}
\tilde{z}_{ij} = \frac{x_{ij} - \min\{x_{1j}, \ldots, x_{nj}\}}{\max\{x_{1j}, \ldots, x_{nj}\} - \min\{x_{1j}, \ldots, x_{nj}\}}.
\label{eq:neg}
\end{equation}

\textbf{Metric Weighting: }

Each node independently calculates weights using relative entropy to
capture how much each metric's distribution deviates from a uniform
reference distribution.
For metric $j$, a node calculates the probability distribution
$p_{ij} = z_{ij} / \sum_{k=1}^n z_{kj}$ (with zero entries replaced by
$\epsilon = 10^{-9}$ before computing $RE_j$), then computes
$RE_j = \sum_{i=1}^{n} p_{ij} \log\left(p_{ij}/q_j\right)$,
where $q_j = 1/n$ is the uniform reference distribution over $n$ nodes.
The dynamic weight for metric $j$ is
$w_j = (1 - RE_j) / \sum_{k=1}^m (1 - RE_k)$,
where weights are clipped to $[0,1]$ before normalization if $RE_j > 1$.

\textbf{Decentralized TOPSIS Calculation: }
Using locally computed weights, each node computes its weighted
normalized decision matrix $v_{ij} = w_j \cdot z_{ij}$, then determines
ideal ($A^+$) and negative-ideal ($A^-$) solutions across all metrics:
\begin{align}
   A^+_j &= \max_i(v_{ij}) \text{ or } \min_i(v_{ij}) \label{eq:eq8} \\
   A^-_j &= \min_i(v_{ij}) \text{ or } \max_i(v_{ij}) \label{eq:A}
\end{align}
choosing max or min based on whether the metric represents a benefit or
cost. Separation measures from these ideal points are
\begin{equation}
S_i^{\pm} = \sqrt{\sum_{j=1}^m (v_{ij} - A_j^{\pm})^2},
\label{eq:measure}
\end{equation}
leading to the relative closeness calculation
\begin{equation}
C_i = \frac{S^-_i}{S^+_i + S^-_i}.
\label{eq:close}
\end{equation}

\textbf{Policy Integration} \label{sec:policy-int}
Each node adjusts its TOPSIS scores based on policy compatibility:
\begin{equation}
C_{adjusted}[node] = C[node] \cdot (1 + compScore),
\label{eq:comp}
\end{equation}
where the compatibility score is
\begin{equation}
compScore = \frac{|sharedPolicies|}{|requiredPolicies|},
\label{eq:comp1}
\end{equation}
with \textit{requiredPolicies} denoting the initiating node's policy
set (defaulting to 1 if empty).

The Favor score for node $i$ is the policy-adjusted TOPSIS closeness:
\begin{equation}
Favor_i = C_{\text{adjusted}}[i] = C_i \cdot (1 + \text{compScore}_i),
\label{f}
\end{equation}
where $C_i$ is the TOPSIS relative closeness (Equation~\ref{eq:close}) and
$\text{compScore}_i$ is the policy compatibility score (Equation~\ref{eq:comp1}).

\textbf{Policy Dissemination} \label{sec:gossip}
Nodes maintain awareness of other nodes' policies through a
gossip-based discovery protocol.
Each node
periodically broadcasts a summary of its local policies to its
neighbors; on receiving a neighbor's summary, a node requests any
missing policies and updates its local view. When a new replication
request requires a policy, the source node first attempts to reuse an
existing compatible policy at a candidate node; if no compatible policy
exists and the target has capacity, the source deploys a new policy,
falling back to an alternative node if necessary.

\textbf{Node Selection}
Each node independently selects replication targets using an adaptive
threshold
\begin{equation}
threshold = \text{mean}(C_{adjusted}) + k \cdot \text{std}(C_{adjusted}),
\label{eq:thre}
\end{equation}
where $k = 0$ in all experiments, selecting all nodes above the mean
adjusted score. Nodes with $C_{adjusted} > threshold$ are considered
viable replication targets; for required $N$ replicas, the top $N$
nodes by adjusted score are selected. Each node repeats this evaluation
at regular intervals (e.g., every 5 minutes) to adapt to changing
conditions.

\textbf{Properties}
\myframework{} delivers three properties that follow from the protocol
described above. Their statement is informal; convergence is supported
empirically in Section~\ref{sec:conv}.

\textbf{Policy Satisfaction.} Every replication decision respects the
local policies of all participating nodes. The two-phase protocol
(Section~\ref{sec:model}) completes only when each target node
explicitly accepts based on its own policy verification, so no
completed operation can violate a participant's local constraints.

\textbf{Liveness.} Under bounded message delays $\Delta$ and crash
failures $f < N/2$, replication requests complete provided (i)~a
policy-compatible configuration of nodes exists, (ii)~the system is
stable for at least $2\Delta$ time (no new policies deployed, no
membership changes), and (iii)~sufficient compatible nodes are
reachable. The bounded-delay assumption ensures every message
exchange completes within $2\Delta$ in the worst case.

\textbf{Convergence.} \myframework{} converges to a stable
configuration in $O(D \log N)$ rounds, where $D$ is the network
diameter. Policy state propagates through the gossip protocol
one hop per round, so complete
dissemination across a diameter-$D$ network requires at most $D$
rounds. The entropy-weighted ranking over $N$ candidates resolves in
$O(\log N)$ rounds of pairwise local comparisons.
This argument is informal rather than a proof. The simulation in
Figure~\ref{fig:conv} is consistent with it, showing convergence within
4--8 rounds on a 100-node random topology.

Given a network with $N$ nodes, $M$ metrics, and network diameter $D$,
\myframework{} exhibits complexity bounds of $O(D \log N + MN)$ time and
$O(MN)$ space: $O(D \log N)$ for policy propagation, $O(MN)$ for node
evaluation, and storage for the normalized decision matrix and
policies.

\section{Evaluation}
We evaluate \myframework{} on the NSF FABRIC testbed
across ten geographically distributed nodes and through a 100-node
simulation that examines the convergence claim of
Section~\ref{sec:algo}.

\subsection{FABRIC Testbed Experiments} \label{exp}

\subsubsection{Experimental Setup}

We deployed \myframework{} on the NSF FABRIC testbed using ten
geographically distributed nodes: MICH, NEWY, TACC, WASH, ATLA, DALL,
MAX, MASS, SALT, and STAR. Each node in this configuration serves dual
roles as both data source and client, enabling comprehensive evaluation
across diverse network paths and conditions. The experimental framework
measures performance through periodic collection of network metrics
(RTT, available bandwidth, latency), system parameters (storage
capacity, current load), and performance indicators (transfer speed,
node popularity).

Our evaluation compares \myframework{} against two baseline approaches:
geographical proximity-based selection (closest nodes) and random node
selection. These represent deployed-but-policy-unaware
strategies and serve as references against which the value of
policy-aware selection can be measured; comparison against policy-aware
baselines such as GNSGA~\cite{wang2023gnsga} and
DataFall~\cite{moghaddam2018datafall} is an important direction for
future work.
For each test configuration, we uploaded files to client
nodes and measured replication performance when distributing to three
destination nodes. To account for
network variability, we repeated each experiment three times per client
node across different network conditions.
We report mean values throughout; given the three-repetition
budget and the uncontrolled background traffic typical of a shared
testbed, the absolute numbers should be read as indicative rather than
as confidence-bounded estimates.
All measurements were normalized
before calculating Favor scores in Equation \ref{f}.

GNSGA~\cite{wang2023gnsga}, a decentralized replication system also evaluated on
FABRIC, is not included as a baseline because it operates without
node policies by design; a direct comparison would measure
architectural scope rather than algorithmic efficiency, and the
differing experimental configurations preclude a controlled
performance comparison.

\subsubsection{Performance Results}
Our analysis focuses on three key performance metrics: replication time,
resource utilization, and load distribution.

\begin{figure}[h]
\centering
\includegraphics[width=\linewidth]{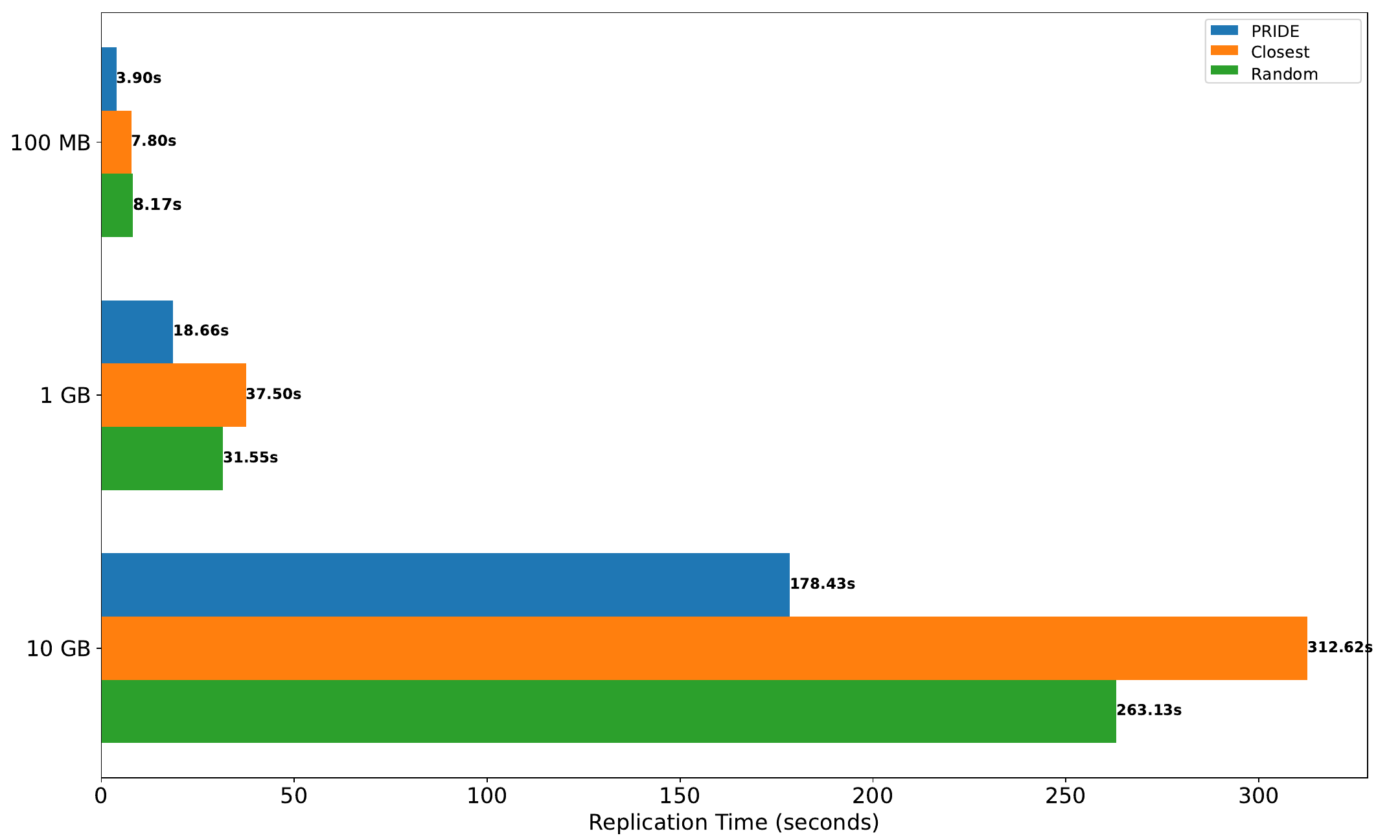}
\caption{Replication Time for Different Sizes}
\label{fig:time}
\end{figure}

Figure~\ref{fig:time} presents replication times for three file sizes
(100\,MB, 1\,GB, and 10\,GB). \myframework{} is the fastest strategy at
every size: 3.90\,s against 7.80\,s (Closest) and 8.17\,s (Random) for
100\,MB, 18.66\,s against 37.50\,s and 31.55\,s for 1\,GB, and 178.43\,s
against 312.62\,s and 263.13\,s for 10\,GB. For 10\,GB files this is a
43\% reduction relative to Closest and 32\% relative to Random. Closest
is slower than Random for the two larger sizes.
Looking at individual transfers with MICH as the source node replicating
to nine potential destinations, for 100MB files, \myframework{} achieved
replication times between 0.4202 and 1.8734 seconds, demonstrating
superior performance compared to both alternatives. While the Closest
strategy showed comparable performance for some nodes (e.g., WASH), it
performed worse overall. The Random strategy
consistently showed the longest replication times, reaching up to
3.3219 seconds. The performance gap widened further for larger files
(1GB and 10GB), with \myframework{} consistently outperforming others,
especially for certain nodes like STAR. Replication times increase
significantly with file size, as expected.

\begin{figure}[h]
\centering
\includegraphics[width=\linewidth]{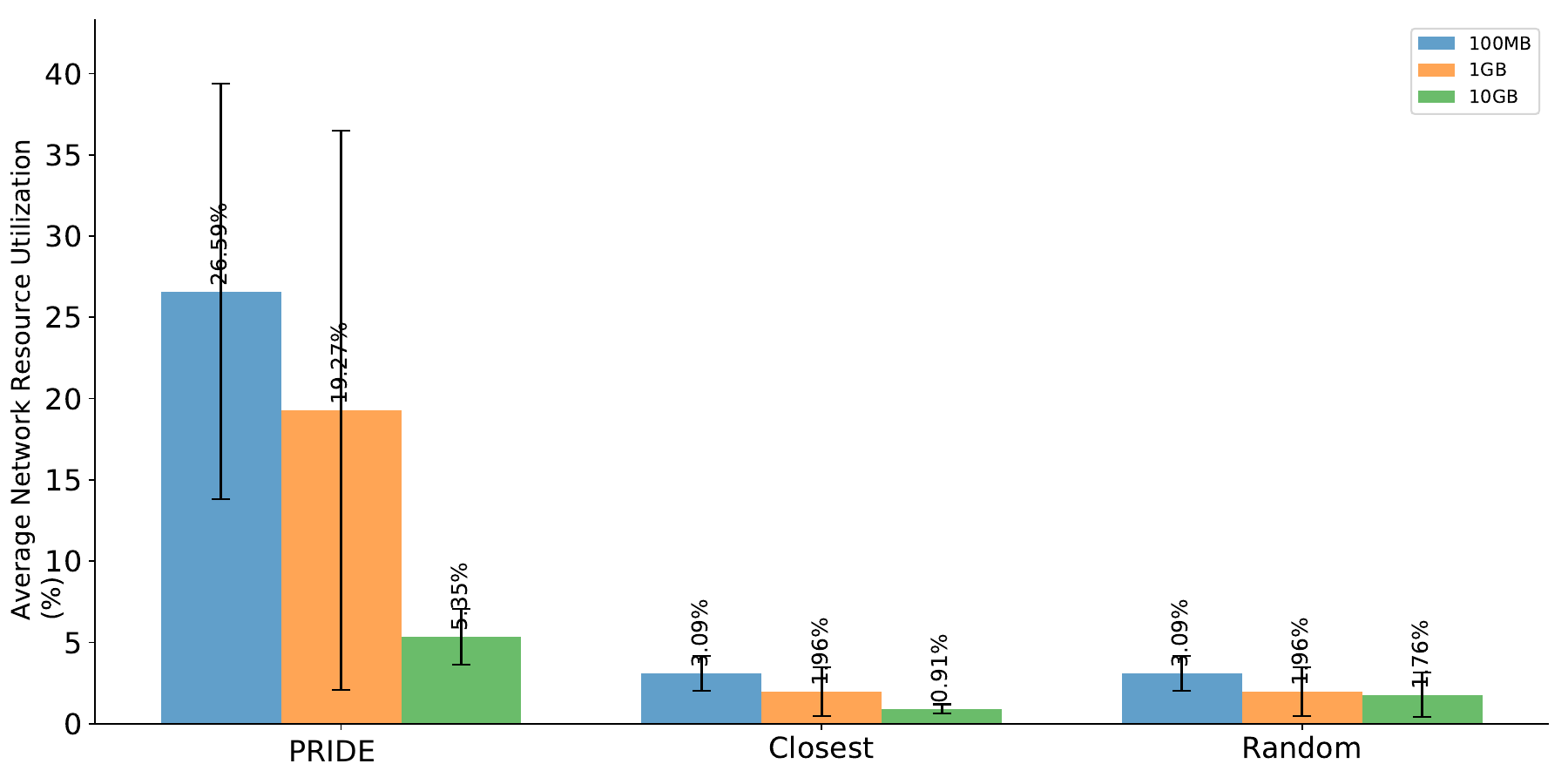}
\caption{Network Resource Utilization Comparison}
\label{fig:util}
\end{figure}

Network resource utilization measurements reveal \myframework's
efficiency in bandwidth usage. Figure~\ref{fig:util} shows the average
percentage of available bandwidth utilized during replication, with
error bars showing the spread. \myframework{} averages 26.59\%,
19.27\%, and 5.35\% for 100\,MB, 1\,GB, and 10\,GB files, against
3.09\%, 1.96\%, and 0.91\% for Closest and 3.09\%, 1.96\%, and 1.76\%
for Random, i.e., between 3$\times$ and 9.8$\times$ higher at the same
file size. The spread for \myframework{} is large, particularly for
1\,GB files. With NEWY as the source node, \myframework{} achieved
utilization rates between 12.45\% to 43.43\% for 100MB files,
significantly outperforming random selection's range of 3.93\% to
7.73\%. The Closest strategy matched \myframework's peak utilization in
specific cases (43.43\% for WASH), but it showed consistently lower
utilization across other nodes. For 1GB and 10GB files, all strategies
show significantly reduced utilization compared to 100MB transfers;
\myframework{} maintains the highest utilization, indicating
it is making effective use of available network resources.

Load distribution analysis demonstrates \myframework's ability to
balance replication tasks across the network. We tracked node selection
frequencies using 100MB files and calculated selection percentages as
the ratio of node selections to total replications, using the formula:
$ \text{Selection Percentage} = \left( \frac{\text{Number of times node was selected}}{\text{Total number of replications}} \right) \times 100\% $.

\begin{figure}[h]
\centering
\includegraphics[width=\linewidth]{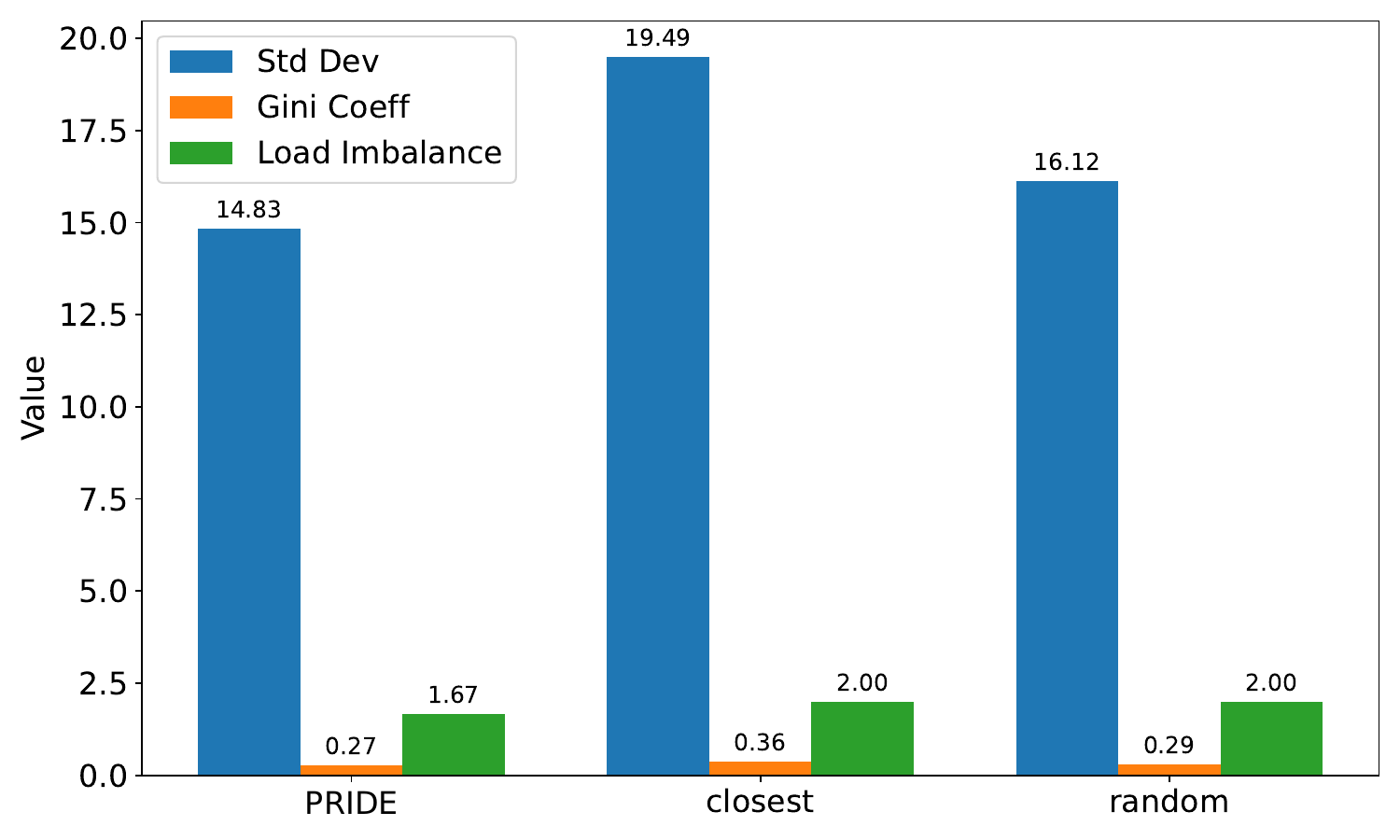}
\caption{Standard Deviation vs Gini Coefficient vs Load Imbalance of Selection Percentages}
\label{fig:ld3}
\end{figure}

We then use these percentages to derive load distribution metrics,
including Standard Deviation, which measures the dispersion of
selection frequencies across nodes with lower values indicating more
balanced distribution; Gini Coefficient, which ranges from 0 (perfect
equality) to 1 (perfect inequality) to assess selection fairness; and
Load Imbalance, which calculates the ratio between maximum and average
selection frequencies to identify potential hotspots. These metrics
work together to provide a comprehensive view of load balancing --
Standard Deviation captures overall variance, Gini Coefficient
quantifies selection equality, and Load Imbalance identifies worst-case
scenarios in the replication system.

Figure \ref{fig:ld3} quantifies this balance through these three
metrics for the \myframework{}, Closest, and Random strategies.
\myframework{} achieved the lowest standard deviation (14.83), indicating
a more even distribution of load compared to the closest and random
strategies. The Gini coefficients are low for all strategies (0.27 for
\myframework{}, 0.36 for Closest, and 0.29 for Random); \myframework{}
has the lowest. \myframework{} also demonstrates the
lowest load imbalance (1.67), compared to closest and random
strategies, indicating it achieves the most balanced load distribution.

\paragraph{Policy-Driven Replication Analysis}
\begin{figure}[h]
\centering
\includegraphics[trim={5cm 4cm 5cm 4cm}, clip, width=\linewidth]{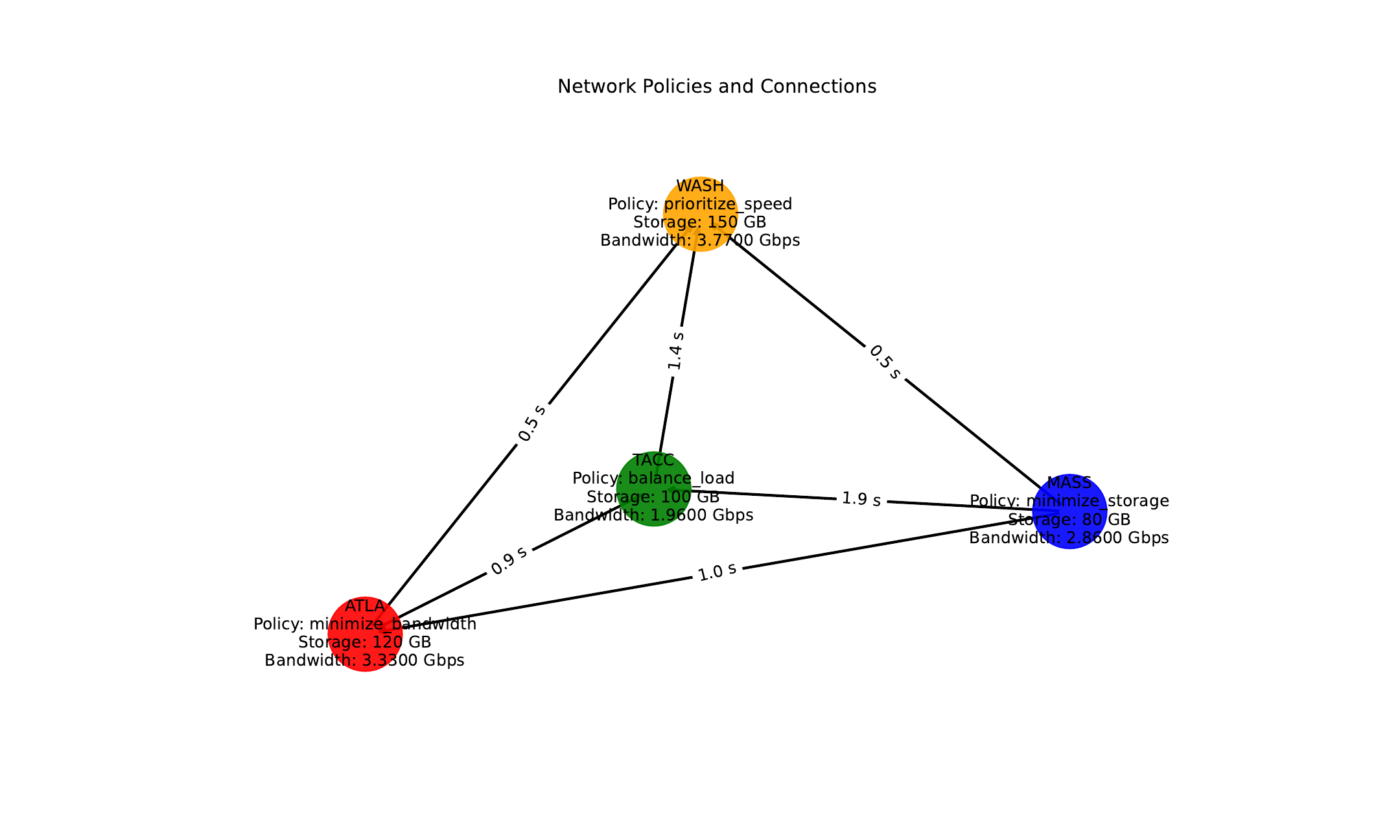}
\caption{\myframework{} with policy sharing}
\label{fig:ps}
\end{figure}
To evaluate \myframework's effectiveness in policy-driven decision
making, we conducted detailed experiments with four nodes (TACC, WASH,
ATLA, MASS) with different policies and resource configurations
(Figure \ref{fig:ps}). This setup is a realistic geo-distributed system
with varying node capabilities and policy requirements. We tested
replication decisions across three file sizes: 10 MB, 20 MB, and 30 MB.
In this experiment each node carries a single policy label, so
the policy-compatibility score $compScore$ in
Equation~(\ref{eq:comp1}) takes binary values; demonstrating the
continuous behavior of $compScore$ under multi-policy nodes is left as
future work.

\begin{figure}[h]
\centering
\includegraphics[width=\linewidth]{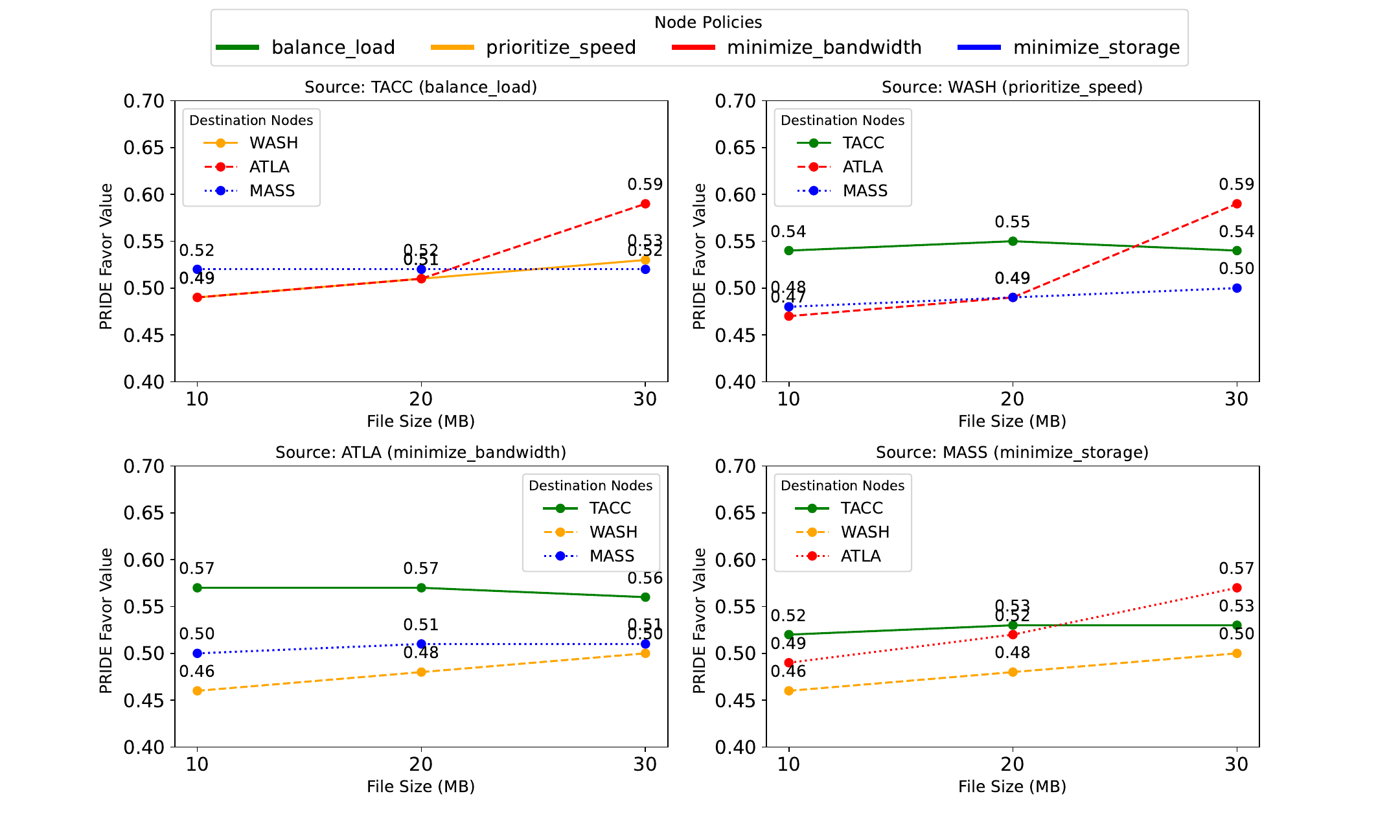}
\caption{Favor Values for Different File Sizes and Sources}
\label{fig:ps2}
\end{figure}

Figure \ref{fig:ps2} demonstrates \myframework's ability to balance
multiple competing factors in replication decisions. MASS, despite
having the lowest storage capacity (80 GB), receives Favor
values comparable to the larger nodes (0.48--0.52) under its
\texttt{minimize\_storage} policy, and the highest value from TACC for
10\,MB and 20\,MB files, showing that raw storage capacity alone does
not determine the ranking. WASH, equipped with the highest bandwidth (3.77 Gbps) and a
\texttt{prioritize\_speed} policy, saw increasing Favor values for
larger file sizes, demonstrating \myframework's adaptation to both
policy and network conditions. TACC maintained consistent Favor
values through its \texttt{balance\_load} policy and moderate resources,
indicating \myframework's capability to maintain system balance while
respecting policies. As file size increases from 10 MB to 30 MB,
ATLA's \texttt{minimize\_bandwidth} policy becomes increasingly
influential, especially for larger transfers, showcasing
\myframework's dynamic adaptation to data volume changes within the
policy framework. The varying transfer times between nodes (e.g.,
1.90s between TACC and MASS) are factored into \myframework's
decisions, balancing geographical constraints with policy preferences.

This experiment highlights \myframework's capability to make
policy-driven replication decisions in a heterogeneous, geo-distributed
environment with shared policies.

\subsection{Convergence at Scale} \label{sec:conv}

To examine the $O(D \log N)$ convergence claim of
Section~\ref{sec:algo} on a network larger than the FABRIC testbed allows, we ran
a 100-node simulation using NetworkX over a random connected topology
with policy sharing levels ranging from 0\% to 75\%.

\begin{figure}[h]
\centering
\includegraphics[width=0.75\linewidth]{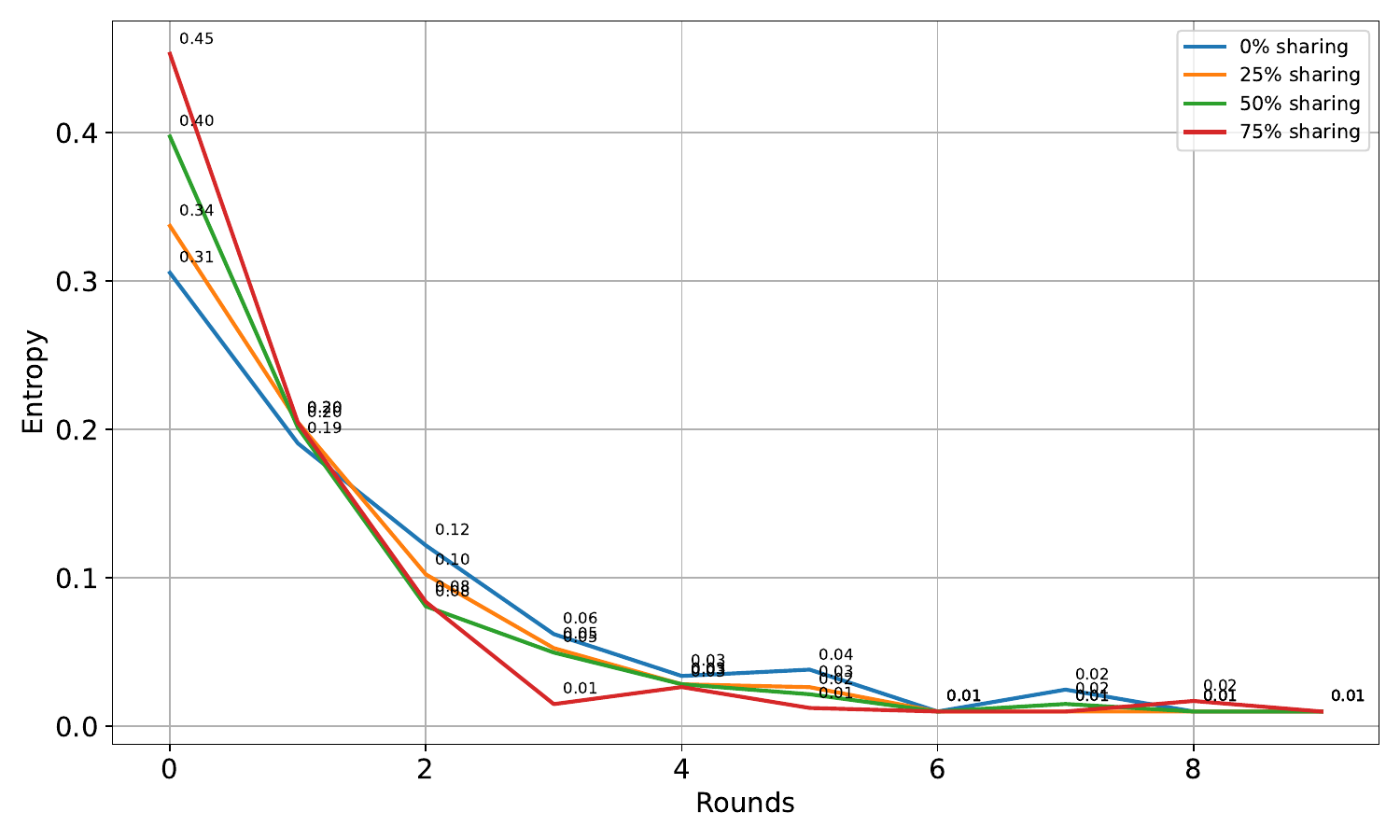}
\caption{Convergence Behavior}
\label{fig:conv}
\end{figure}

Figure \ref{fig:conv} presents the convergence behavior across
different sharing configurations. The analysis reveals that higher
sharing percentages lead to faster convergence despite initial higher
entropy. The system begins with entropy values ranging from 0.31 (0\%
sharing) to 0.45 (75\% sharing), reflecting increased initial
uncertainty with higher sharing levels.
The higher initial entropy at 75\% sharing reflects the larger
volume of policy state that begins propagating simultaneously: more
distinct policy summaries are in flight before any reach consensus,
producing a broader initial distribution.
However, higher sharing percentages converge more rapidly -- the 75\%
sharing configuration reaches an entropy of 0.01 within 4 rounds, while
lower sharing percentages require 6-8 rounds to achieve similar
stability. All configurations eventually stabilize at entropy values
between 0.01-0.02, demonstrating the system's ability to reach
consensus regardless of sharing level.
The convergence within 4--8 rounds for a 100-node random
topology is consistent with the $O(D \log N)$ behavior argued in
Section~\ref{sec:algo}; a single network size cannot by itself confirm
the asymptotic bound.

\section{Conclusion}

In this paper, we presented \myframework{}, a decentralized policy-driven replication system
that combines relative-entropy-weighted multi-criteria ranking with
gossip-based policy dissemination. Using the NSF FABRIC testbed across
ten WAN nodes, we show that \myframework{} reduces replication time, achieves higher network resource utilization,
and produces more balanced load distribution than closest-node and
random selection, while every decision respects the local policies
of the participating nodes. We note two limitations that frame our
next work: experiments in this paper used single-policy nodes; we will extend this to use
multi-policy configurations. We will also compare our work against policy-aware
baselines such as GNSGA~\cite{wang2023gnsga} and
DataFall~\cite{moghaddam2018datafall}.

\begin{acks}
This material is based upon work supported by the National Science
Foundation under Grant Numbers 2019163 and 2126148. The experiments were
conducted on the FABRIC testbed~\cite{fabric}, which is supported by the
National Science Foundation under award CNS-1935966.
\end{acks}

\bibliographystyle{ACM-Reference-Format}
\bibliography{references}

\end{document}